%% file: extended.tex
\documentclass[letterpaper]{article} % DO NOT CHANGE THIS
\usepackage[ccby]{aaai2027} 
\usepackage[hyphens]{url}  % DO NOT CHANGE THIS
\usepackage{graphicx} % DO NOT CHANGE THIS
\usepackage{natbib}  % DO NOT CHANGE THIS AND DO NOT ADD ANY OPTIONS TO IT
\usepackage{caption} % DO NOT CHANGE THIS AND DO NOT ADD ANY OPTIONS TO IT
\usepackage{algorithm}
\usepackage{algorithmic}
\usepackage{multirow}

\usepackage{newfloat}
\usepackage{listings}
\usepackage{subcaption}
\DeclareCaptionStyle{ruled}{labelfont=normalfont,labelsep=colon,strut=off} % DO NOT CHANGE THIS
\floatstyle{ruled}
\newfloat{listing}{tb}{lst}{}
\floatname{listing}{Listing}

\usepackage{booktabs}
\usepackage{amsmath, amssymb}
\usepackage[most]{tcolorbox}
\usepackage{tabularx}

\usepackage{array}
\usepackage{pifont}
\usepackage{xcolor}
\usepackage{soul}

\newcolumntype{Y}{>{\raggedright\arraybackslash}X}

\newcommand{\cov}[1]{\ul{#1}}
\newcommand{\wrong}[1]{\textit{#1}}
\newcommand{\dropcov}[1]{\textbf{#1}\ensuremath{^{\dagger}}}

\newcommand{\useless}[1]{#1\ensuremath{^{\ddagger}}}
\newcommand{\ELID}{[\ldots]}

\DeclareMathOperator{\NDCG}{NDCG}

\title{Fill in the Blanks: Efficient Cloze-Based User Profiling for Personalized Recommendation}
\author{
    Hongren Wang\textsuperscript{\rm 1}, Tianjun Wei\textsuperscript{\rm 2}\corresponding,  
    Yingpeng Du\textsuperscript{\rm 3}\corresponding, Jie Zhang\\
}
\affiliations{
    Nanyang Technological University, Singapore \\
    \textsuperscript{\rm 1}hongren001@e.ntu.edu.sg \quad  \textsuperscript{\rm 2}tjwei2-c@my.cityu.edu.hk \quad  \textsuperscript{\rm 3}dyp1993@pku.edu.cn
}

\begin{document}
\setlength{\textfloatsep}{10pt plus 2pt minus 2pt}
\setlength{\intextsep}{10pt plus 2pt minus 2pt}
\setlength{\floatsep}{10pt plus 2pt minus 2pt}
\setlength{\abovecaptionskip}{5pt}

\maketitle

\begin{abstract}
Utilizing LLMs to profile users has emerged as a promising paradigm for accurate recommendation. However, most existing methods rely on free-form profiling, which incurs massive computational cost and latency in both the training and inference phases. Specifically, exploring user profiles with reinforcement learning (RL) increases computational overhead across repeated rollouts, while the token-level autoregression of LLMs over millions of users further compounds these costs. Notably, we observe that user profiles summarized by LLMs are essentially \emph{form-free} rather than \emph{semantic-free}, they can be covered by a finite set of templates with cloze blanks. Motivated by this, we propose \textbf{\textsc{ClozeRec}}, a cloze-based personalized user profiling framework that enhances both effectiveness and efficiency across training and inference for recommendation. Specifically, our framework operates in two stages. First, we design an iterative process to distill a domain-aware template base from effective free-form profiles, comprehensively covering available profile attributes. Second, we use reinforcement learning to train a lightweight policy that selects a personalized subset of templates for downstream recommendation tasks. By exploiting the shared structure of template filling, we introduce a tree-attention rollout mechanism to accelerate training, as cloze-based templates share common prefixes across parallel profile generation while requiring shorter inputs. At inference, profiles are efficiently instantiated by populating the selected templates, avoiding costly autoregressive generation and its excessive high-bandwidth memory communication overhead. Extensive experiments on standard benchmarks demonstrate that \textsc{ClozeRec} not only drastically reduces computational cost but also outperforms state-of-the-art recommendation methods. 

% {\renewcommand\thefootnote{\textdagger}\footnote{Code: \url{https://github.com/wanghrrrr1207/clozerec}.}}
\end{abstract}
%     \link{Code}{https://github.com/wanghrrrr1207/clozerec}

\section{Introduction}
Conventional recommender systems typically represent each user as a latent vector learned from interaction data. Such representations are inherently opaque, lacking interpretability and semantic transparency. The emergence of large language models (LLMs) enables users to be represented through natural-language profiles that explicitly describe their preferences and behavioral patterns~\cite{sabouri2025temporal,zhang2024gpg}, providing a natural foundation for personalized systems ~\cite{geng2022p5,bao2023tallrec}. Existing profile-based recommenders broadly fall into two routes according to how the generated profile is consumed. In an \emph{augmentation-oriented} pipeline~\cite{wei2024llmrec}, LLM-generated user profiles are encoded as auxiliary signals, while recommendation remains in a conventional latent space~\cite{ren2024rlmrec}. Such methods retain the scalability of established recommenders such as LightGCN~\cite{he2020lightgcn}, by transforming textual profiles into graph features or dense representations compatible with the downstream model. However, this transformation obscures the explicit semantics
and inspectability that motivate textual profiling and the profile generator is typically not directly trained with the downstream recommendation objective, despite requiring a full LLM generation pass for each user. The second route retains user profiles in natural language and feeds them directly into LLM-based recommenders~\cite{yue2023llamarec}. While preserving their explicit semantics and enabling direct reasoning over user preferences and item information, these profiles remain only coarsely tailored to recommendation, as their generation is not further refined by downstream task feedback~\cite{zhou2024language,kim2024exp3rt}. 

\begin{figure}[t]
    \centering
    \includegraphics[width=0.95\linewidth]{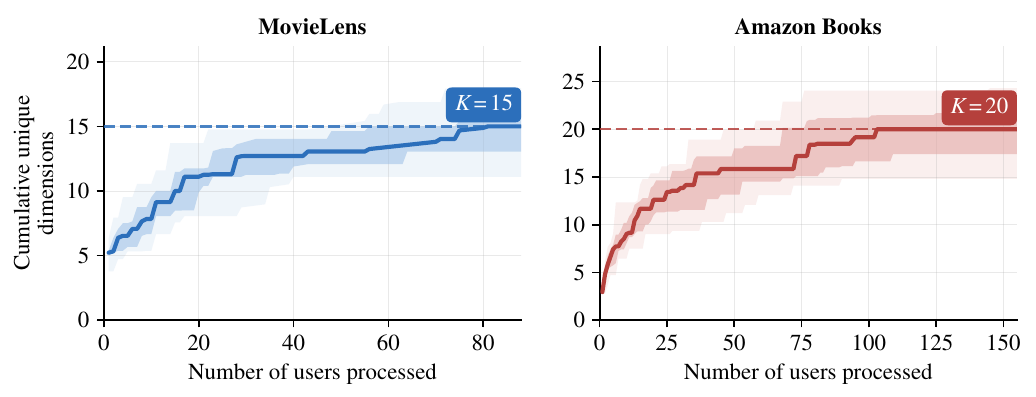}
    \caption{%
        \textbf{Profile dimensions saturate as more users are processed.}
        We use \texttt{gpt-5.4-nano} to generate free-form profiles
        from user histories and distill them into \emph{profile dimensions} over $10$ independent runs on Movielens and Amazon Books. The solid line, dark band, and light band show the median, interquartile range, and min--max envelope of the cumulative number of unique dimensions, respectively. On both datasets, the count consistently
        plateaus across different samples. After merging semantically equivalent dimensions, we obtain compact bases of $K{=}15$ for MovieLens and $K{=}20$ for Amazon Books, indicated by the dashed lines.}
    \label{fig:intro}
\end{figure}

Recent methods utilize preference optimization or reinforcement learning (RL) to refine profile generators according to downstream recommendation performance~\cite{gao2025langptune,wang2025lettingo,chen2026duetjointexplorationuser}. However, RL over free-form profiles is prohibitively expensive since it requires sampling and evaluating multiple candidates for each user, and every rollout invokes full autoregressive generation for variable-length sequences during training. The same bottleneck persists at inference, as instantiating or updating free-form profiles requires sequential token-by-token decoding, whose memory-bandwidth-bound nature incurs substantial latency when applied to large user populations~\cite{yue2023llamarec,fu2024lookahead}. We revisit what is truly ``free'' in free-form profiling and make a key observation: \emph{its freedom lies primarily in surface realization rather than semantic scope}. Although profile descriptions vary substantially across users, the underlying preference information can be organized into a finite set of \emph{profile dimensions}. As shown in Figure~\ref{fig:intro}, the cumulative number of unique dimensions consistently plateaus across different user samples. This empirical saturation motivates reformulating free-form profiling as personalized dimension selection and cloze filling over a shared, data-driven template base.

% Beyond producing a single block of free text, some methods organize profiles into a more \emph{structured} form ~\cite{bang2025pure, kang2026multi}. Crucially, however, such structure is introduced for \emph{controllability and maintainability}, not efficiency: these methods still rely on per-user LLM generation or extraction, and thus inherit the same free-form generation cost. Moreover, they face complementary limitations on the profiling side---a hand-specified schema imposes a closed-world coverage bottleneck and is shared indiscriminately across users, whereas freely extracted structure offers no guarantee of comprehensive or task-aligned coverage. This raises a central question: \emph{can structure be turned into a source of efficiency, while simultaneously ensuring comprehensive coverage and per-user adaptivity as free-form profiling?}

% To verify this, we randomly sample users and conduct $10$ independent runs on MovieLens and Amazon Books, generating free-form profiles from their histories, and distilling and merging semantically equivalent dimensions. As shown in~\ref{fig:intro}, the cumulative number of unique dimensions consistently plateaus across different user samples; after post-processing, this yields compact dimension bases of $K{=}15$ and $K{=}20$, respectively. This empirical saturation motivates reformulating free-form profiling as personalized dimension selection and cloze filling over a shared, data-driven template base.

Building on this insight, we propose \textsc{ClozeRec}, which reformulates task-aligned profiling from open-ended generation into personalized dimension selection and cloze completion over a shared template base. The framework operates in two stages. We first distill a domain-aware base of cloze templates from effective free-form profiles, with each template corresponding to one profile dimension. Second, we train a lightweight policy with Group Relative Policy Optimization (GRPO)~\cite{shao2024deepseekmath,guo2025deepseekr1} that selects a personalized subset of dimensions for each user, guided by rewards from the downstream recommendation task, yielding task-optimized rather than generic profiles. Beyond bounding the profile space, the cloze formulation itself carries a structural property that can be turned into computational gains. Since the template base is fixed and shared across the domain, the selected dimensions instantiate predefined template segments, leaving only the corresponding slot values to be autoregressively decoded. Therefore, we exploit this regularity with a tree-attention rollout mechanism~\cite{miao2023specinfer,cai2024medusa} that organizes parallel rollouts into a prefix tree, computing the shared template segments only once across branches and thereby reducing the dominant cost of RL exploration. At inference, a personalized profile is obtained by simply populating the selected templates, sidestepping costly autoregressive generation and its excessive high-bandwidth memory overhead. Together, \textsc{ClozeRec} turns structure into a source of efficiency across training and inference, while its data-driven template base and reward-guided selection retain the coverage and per-user adaptivity of free-form profiling. Our main contributions are summarized as follows:

\begin{itemize}
    \item \textbf{A new perspective on free-form profiling.} We reveal that the freedom of LLM-generated profiles lies in their \emph{form} rather than their \emph{content}, and empirically demonstrate that the underlying profile dimensions saturate into a finite set on real-world datasets.
    
    \item \textbf{An efficiency-centered profiling framework.} We propose \textsc{ClozeRec}, a cloze-based framework in which an RL policy composes task-tailored profiles through dimension selection and slot filling. With template segments predetermined, our tree-attention rollout evaluates the common scaffold once across parallel GRPO rollouts, cutting exploration cost in training and shortening autoregressive decoding to slot values at inference.
    % and only slot values left to decode, our tree-attention rollout mechanism evaluates the common scaffold a single time across parallel GRPO rollouts, sharply cutting the expense of policy exploration during training and dispensing with token-level generation at inference.

    \item \textbf{Reward-guided personalization.} \textsc{ClozeRec} builds each profile from the dimensions the downstream task relies on, at a fraction of the cost of free-form profiling. GRPO takes rewards directly from the LLM ranker, so selection is personalized to each user while generation stays confined to a few slot values.
    
    % This efficiency makes optimizing profiles directly against recommendation feedback practical. GRPO takes rewards directly from the downstream LLM ranker, steering selection toward each user's needs while keeping profiles human-readable.\textsc{ClozeRec} employs GRPO with the downstream LLM ranker directly providing reward signals, steering dimension selection toward each user's needs and thereby keeping profiles human-readable and individually adapted as in free-form profiling at a fraction of the cost.  
    \item \textbf{Strong empirical results.} Extensive experiments show that \textsc{ClozeRec} drastically lowers both training and inference cost while surpassing state-of-the-art recommendation methods.
\end{itemize}

\section{Related Work}
\subsection{LLMs for Recommendation}
LLMs have been integrated into recommender systems at different stages of the recommendation pipeline, serving as semantic feature augmentors~\cite{liu2024once}, direct candidate rankers~\cite{hou2024llmrank}, and generative recommenders~\cite{tan2024idgenrec}. Early approaches formulate recommendation as a language task~\cite{geng2022p5,bao2023tallrec}, while subsequent methods either employ LLMs directly for candidate ranking~\cite{yue2023llamarec} or use their world knowledge to enrich user and item representations for conventional recommenders~\cite{xi2024kar,ren2024rlmrec}. LLMs have also been used to simulate user behavior, as in Agent4Rec~\cite{zhang2024agent4rec}, which equips generative agents with profile, memory, and action modules to emulate realistic interactions. The central role of the profile module in such systems highlights natural-language user profiling as an interpretable interface between interaction histories and downstream recommendation.

% A second line uses LLMs directly as rankers or scorers; LlamaRec~\cite{yue2023llamarec}, for example, adopts a two-stage pipeline in which a small sequential retriever proposes candidates and an LLM reranks them via a verbalizer-based scoring head, and PALR~\cite{yang2023palr} fine-tunes a 7B model to rank candidates conditioned on user history. A third line treats the LLM as an external knowledge source rather than the recommender itself: KAR~\cite{xi2024kar} elicits reasoning knowledge about user preferences and factual knowledge about items, condensing them into augmented vectors that enhance arbitrary backbone models, and RLMRec~\cite{ren2024rlmrec} aligns LLM-derived semantic representations with collaborative embeddings.

% Despite their gains, a recurring bottleneck across these approaches is the cost of LLM inference, since autoregressive decoding is prohibitively slow and memory-intensive for the millions of users in real-world deployment~\cite{yue2023llamarec,xi2024kar}.

\subsection{LLM-based User Profiling}
Existing methods commonly prompt LLMs to summarize user histories into free-form natural-language profiles. PALR~\cite{yang2023palr} constructs preference profiles from watched items and keywords, GPG~\cite{zhang2024gpg} introduces an intermediate profile-generation step for personalization, and PURE~\cite{bang2025pure} incrementally updates profiles from newly observed user feedback. More recent approaches further align profile generation with downstream recommendation performance through reinforcement learning or preference optimization~\cite{gao2025langptune,wang2025lettingo}. Despite improved personalization, these methods generally retain open-ended profile generation, which produces lengthy unstructured contexts and requires costly autoregressive decoding. Task-aligned approaches additionally generate and evaluate multiple candidate profiles during optimization, further increasing training cost.
% In contrast, ClozeRec represents user preferences using a finite base of cloze templates and learns to construct task-aligned profiles for individual users.
% Its fixed template structure restricts generation to short slot values and enables shared-prefix computation across parallel rollouts, substantially reducing both training and inference overhead.

% \section{Implementations}

% \subsection{Preliminaries and Problem Formulation}
% \label{sec:prelim}
\begin{figure*}[t]
    \centering
    \includegraphics[width=\textwidth,
        % height=0.8\textheight,
        trim=12 10 12 14,
        clip]{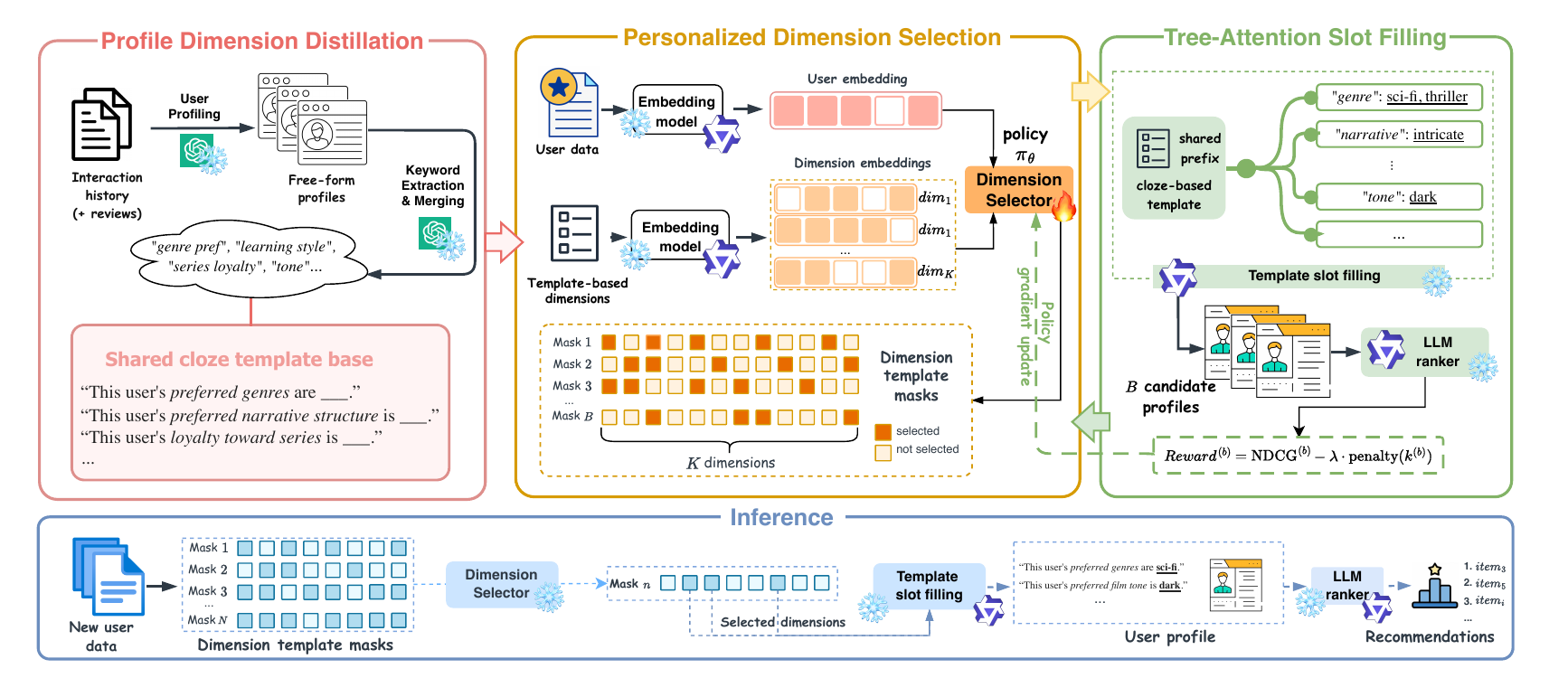}
    \caption{\textbf{Overview of \textsc{ClozeRec}.} (1) We distill free-form LLM profiles into a saturated set of $K$ dimensions, each realized as a cloze template. (2) A lightweight MLP policy samples $B$ candidate masks over these dimensions for each user. (3) Each mask is instantiated by filling only the template slots; tree attention exploits the shared template prefixes to reduce $B$ forward passes to one, and the frozen LLM ranker scores the resulting profiles to form the reward, which combines NDCG with a bilateral range penalty on $k^{(b)}$. (4) At inference, the trained policy selects one mask, and the filled profile conditions the frozen ranker. The bottom panel shows an end-to-end example on Amazon Books.}
    \label{fig:pipeline}
\end{figure*}

\section{Methodology}
\subsection{Overview}
\label{sec:overview}
Each user $u \in \mathcal{U}$ is associated with an interaction history $H_u = (i_1, i_2, \dots, i_t)$ over an item set $\mathcal{I}$, optionally accompanied by auxiliary text $R_u$ such as reviews. From these user signals, an LLM first generates free-form profiles, from which we distill a finite set of $K$ profile dimensions $\mathcal{D} = \{d_1, \dots, d_K\}$, each realized as a cloze-style template. Profiling then reduces to selecting a personalized subset of dimensions $S_u \subseteq \mathcal{D}$ and instantiating the corresponding templates into a natural-language profile $P_u$. To align this process with the recommendation task, the selection policy $\pi_\theta(m \mid u)$ is optimized with the downstream ranking performance of a frozen LLM ranker $f_{\text{LLM}}$ as the reward signal, so that the resulting profiles are tailored to the recommendation task rather than generic description. Figure~\ref{fig:pipeline} illustrates the overall framework of \textsc{ClozeRec}, which operates in four stages. The following subsections detail each component.

\subsection{Profile Dimension Distillation}
\label{sec:distill}
As established earlier, profile dimensions distilled from free-form profiles saturate into a closed set. Each distilled dimension $d$ is converted into a cloze-style template $T_d$: a fixed natural-language sentence with a blank to be filled with the user-specific value, e.g., \emph{``The user's preferred genre is \underline{\hphantom{xxxx}}.''} Profile construction is thus reduced to completing the blanks of the selected templates with values inferred from the user's interaction history, in place of open-ended text generation. First, it confines decoding to a handful of slot tokens per template, so the per-user inference cost no longer scales with profile length. Second, as all users draw from the same template base, profiles built from overlapping subsets share identical template segments, a structural regularity we later exploit to accelerate RL training.

\subsection{Personalized Dimension Selection via GRPO}
\label{sec:selection}
Effective user profiles are inherently personalized, as their value lies in capturing user-specific characteristics to each user. Our cloze-based formulation localizes this personalization into a single decision: with the shared base fixed across users, per-user variation is fully determined by the selected dimension subset, which a lightweight policy can govern. However, dimension selection admits no direct supervision, as the utility of a subset can only be assessed through the ranking performance of the fully instantiated profile, which provides an outcome-level, non-differentiable signal. Optimizing selection against such feedback naturally constitutes a RL problem, where the policy takes selection actions and receives ranking quality as reward. We adopt GRPO which estimates advantages from the relative rewards within a group of sampled candidates without training a separate value network. This also aligns well with our efficiency-oriented setting, where a group of dimension subsets sampled per user can be directly compared by their downstream NDCG to update the policy.

\paragraph{Policy.}
Since the action space is simply which dimensions to include, we use a lightweight MLP to map the user representation together with the $K$ dimension embeddings to per-dimension logits $z_k$, yielding selection probabilities $p_k = \sigma(z_k)$ for each dimension $d_k$, $k \in \{1, \dots, K\}$. The selection is represented by a binary mask $m \in \{0,1\}^K$, where $m_k = 1$ indicates that dimension $d_k$ is included, and the policy factorizes as independent Bernoulli variables:
{\footnotesize
\begin{equation}
\pi_\theta(m \mid u) = \prod_{k=1}^{K} p_k^{\, m_k}\,(1 - p_k)^{\, 1 - m_k}.
\end{equation}
}
\paragraph{Reward design and policy optimization.}
For each user we sample a group of $B$ masks $\{m^{(b)}\}_{b=1}^{B}$ from the old policy $\pi_{\theta_{\text{old}}}$, instantiate each into a profile, and evaluate it with the downstream ranker $f_{\text{LLM}}$. The reward couples the resulting NDCG with our key design, a \emph{bilateral range penalty} on the number of selected dimensions $\hat{k}^{(b)} = \sum_{k=1}^{K} m^{(b)}_k$:
{\footnotesize
\begin{equation}
\label{eq:reward}
\begin{split}
R^{(b)} = \underbrace{\NDCG\big(m^{(b)}\big)}_{R_{\text{LLM}}}
  - \lambda \Big[
    &\max\!\big(0,\, \tau_{\text{low}} - \hat{k}^{(b)}\big) \\[-5pt]
    &+ \max\!\big(0,\, \hat{k}^{(b)} - \tau_{\text{high}}\big)
  \Big].
\end{split}
\end{equation}
}
Unlike a one-sided sparsity term, the two hinges penalize subsets that are either too sparse ($\hat{k}^{(b)} < \tau_{\text{low}}$), which underspecifies the user, or too dense ($\hat{k}^{(b)} > \tau_{\text{high}}$), which reintroduces redundant dimensions and inflates inference cost. This confines the selection to a compact, informative range $[\tau_{\text{low}}, \tau_{\text{high}}]$ without hard-coding a fixed size. The effect of $\lambda$ and the range is analyzed in the experiments.

Advantages are then obtained by standardizing rewards within the group,
{\footnotesize
\begin{equation}
\hat{A}^{(b)} = \frac{R^{(b)} - \mu_R}{\sigma_R + \delta},
\qquad
\mu_R = \tfrac{1}{B}\textstyle\sum_b R^{(b)},\;\;
\sigma_R = \mathrm{std}\big(\{R^{(b)}\}\big),
\end{equation}
}
and the policy is updated with the PPO-clipped surrogate together with an entropy bonus that encourages exploration, where $r^{(b)}(\theta) = \pi_\theta(m^{(b)}\!\mid\! u) /\pi_{\theta_{\text{old}}}(m^{(b)}\!\mid\! u)$:
{\footnotesize
\begin{equation}
\begin{split}
\mathcal{L}(\theta) = -\frac{1}{B}\sum_{b=1}^{B}
  \min\!\Big(
    r^{(b)}\hat{A}^{(b)},\;
    \mathrm{clip}\big(r^{(b)}, 1\!-\!\epsilon,
    1\!+\!\epsilon\big)\hat{A}^{(b)}
  \Big) \\
  - \beta_t\,\mathcal{H}(u),
\end{split}
\end{equation}
}
where $\mathcal{H}(u) = \sum_{k=1}^{K} h(p_k)$ is the summed binary entropy over the selection probabilities and $\beta_t$ is linearly annealed over training. Hyperparameter settings are summarized in Appendix of the supplementary material.
% Remaining details (logit clipping, advantage clamping, and
% flat-group gating) are provided in
% Appendix~\ref{app:impl}.

\subsection{Tree-Attention Reward Rollout}
\label{sec:tree}
A defining property of our training scheme is that the optimization signal originates directly from the downstream task, where a candidate profile is judged solely by the ranking performance induced through a frozen $f_{\text{LLM}}$ (Eq.~\eqref{eq:reward}), without any surrogate objective in between. This direct coupling, however, is precisely what makes RL exploration expensive. Since the reward is only defined on fully constructed profiles, every one of the $B$ masks sampled per user must be materialized into text before scoring. Under free-form profiling, this entails $B$ independent autoregressive generations per rollout, each decoding a complete profile from scratch. Thus, the exploration cost grows linearly with both the group size and the profile length, which is exactly why prior work resorts to cheaper proxy rewards.

% Our cloze-based formulation dissolves this tension. The template base is constructed once in the dimension distillation stage (Stage 1 in Figure~\ref{fig:pipeline}), so the text of every template is known in advance. Therefore, for any sampled mask, the tokens of its selected templates require no generation at all, and only the slot values are autoregressively decoded. Moreover, since all $B$ candidates draw on the same base, the template segments they share need not even be recomputed across candidates, which we exploit next.
\paragraph{Prefix-sharing via tree attention.}
Our cloze-based formulation dissolves this tension. The template base is constructed once in the dimension distillation stage (Stage 1 in Figure~\ref{fig:pipeline}), so the text of every template is known in advance. Therefore, for any sampled mask, the tokens of its selected templates require no generation at all, leaving only the slot values to be decoded. Formally, each sampled mask $m^{(b)}$ induces a profile
{\footnotesize
\begin{equation}
P^{(b)} \;=\;
\bigoplus_{k:\, m^{(b)}_k = 1}
\big[\, T_k \,\|\, s_k \,\big],
\end{equation}
}
where $\oplus$ denotes ordered concatenation over the selected dimensions, $T_k$ is the fixed text of template $k$, and $s_k$ is its filled slot produced by a frozen LLM that reads the user's history and completes the template. This decomposition further yields an exploitable invariance. The policy acts only on dimension selection, while slot filling is delegated to the frozen LLM and receives no gradient update throughout training. For a given user, all slot values can therefore be precomputed once by the same frozen LLM before training and merely concatenated during rollouts. Since all $B$ candidates draw on the same base, reward evaluation requires no autoregressive decoding and reduces to a single prefill over each candidate's prompt. Redundancy nonetheless persists across rollouts: each of the $B$ prefills separately reprocesses the content common to the whole group, namely the task instruction, the candidate items, and the template scaffold. We eliminate exactly this repetition by organizing the $B$ candidates into a prefix tree $\mathcal{T}$ and applying tree attention.

% Since all $B$ candidates draw on the same base, the segments they share need not be recomputed per rollot, which we exploit by organizing the $B$ candidates into a prefix tree $\mathcal{T}$. Consequently, reward evaluation involves no autoregressive decoding at all and reduces to a single
% prefill over its prompt. Yet redundancy persists across rollouts, as each of the $B$ prefills separately reprocesses the prompt content common to the whole group, namely the task instruction, the candidate items, and the template scaffold. Tree attention eliminates exactly this repetition.

To enlarge the shared prefix, we deliberately order the ranking prompt so that all user-agnostic content precedes the user-specific content: the task instruction and the full candidate list appear before the preference lines, pushing the branching point of $\mathcal{T}$ as late as possible. The group is then merged into one tree-structured prefill, where this shared prefix forms the root path \emph{computed only once}, and each branch carries only its own dimension lines and slot values. Since slot values are precomputed, the per-branch content requires no generation, so the group collapses from $B$ forward passes into one over $\mathcal{T}$. For each user, \emph{a full rollout thus costs exactly one forward}. Letting $L_{\text{shared}}$ denote the tokens common to all rollouts and $L_s$ the per-rollout dimension and slot text, this reduces the cost per group from
$\mathcal{O}\big(B\,(L_{\text{shared}} + L_s)\big)$ to
$\mathcal{O}\big(L_{\text{shared}} + B\,L_s\big)$;
as $L_s \ll L_{\text{shared}}$ in practice, scoring an
entire group approaches the cost of evaluating one profile (see Table~\ref{tab:efficiency}).

\subsection{Inference Stage}
The efficiency gains are not confined to training. At inference, the trained policy first selects the learned dimension set for the user, and the frozen LLM then populates $n$ slots of the assembled templates in a single call conditioned on the interaction history. Generation is thereby restricted to the slot values alone, while the instruction and template text require no decoding and are composed by direct concatenation. Crucially, these accelerations are not external add-ons but inherent to the cloze design.

\section{Experiments}
\subsection{Experimental Setup}
\label{sec:setup}
\paragraph{Datasets.}
We evaluate on three public benchmarks from distinct
domains: MovieLens\footnote{https://grouplens.org/datasets/movielens/}, Amazon Books\footnote{https://amazon-reviews-2023.github.io/}, and Yelp\footnote{https://www.yelp.com/dataset}. We retain users with at least $40$ interactions and split them $8{:}1{:}1$ at the user level, and compute GRPO rewards on $500$ held-out validation users. More details in the Appendix.
% For each user, the held-out positive is an item rated $\geq 4$, and the remaining interactions form the history. Each ranking instance contains $10$ candidates, pairing the positive with negatives sampled from a global item pool that excludes the user's interacted items, mixing
% category-matched and randomly drawn negatives, with the positive placed at a random position to avoid position bias.

\paragraph{Baselines and Metrics.}
We compare \textsc{ClozeRec} with seven LLM-based user profiling methods. \textbf{PALR}~\cite{yang2023palr}, \textbf{PURE}~\cite{bang2025pure}, \textbf{UPR}~\cite{ramos2024upr}, and \textbf{APG4RecSim}~\cite{wanyan2026apg4recsim} prompt LLMs to construct user profiles from interaction histories, respectively emphasizing profile keywords, incremental profile updating, transparent natural-language representations, and task-aware attribute extraction. \textbf{DUET}~\cite{chen2026duetjointexplorationuser}, \textbf{LettinGO}~\cite{wang2025lettingo}, and \textbf{LangPTune}~\cite{gao2025langptune} further adapt profile generation using downstream recommendation feedback through reinforcement learning, preference alignment, or end-to-end training. For \textbf{LangPTune}, we adopt the variant that updates only the profile generator while keeping the downstream ranker frozen, consistent with our setting (denoted as \emph{LangPTune-RLSO}). For a controlled comparison, all methods use the same LLM backbones, candidate construction procedure, and prompt layout as ours. We report Hit Ratio at cutoffs $\ell \in {3,5}$ and normalized discounted cumulative gain at cutoffs $\ell \in {3,5,10}$, denoted as HR@$\ell$ and NDCG@$\ell$ respectively. All results are averaged over test users.

\paragraph{Implementation.}
Profile dimension distillation uses GPT-5.4-nano\footnote{https://platform.openai.com/docs/models}, yielding $K{=}15$, $20$, and $18$ dimensions on MovieLens, Amazon Books, and Yelp respectively. To verify that \textsc{ClozeRec} is agnostic to the choice of backbone, we experiment with Qwen3-4B-Instruct~\cite{yang2025qwen3} and Gemma3-4B-Instruct~\cite{gemmateam2025gemma3technicalreport}, each serving as both the frozen ranker and the slot-filling model. The selection policy is a lightweight MLP trained with GRPO. The selection range $[\tau_{\text{low}}, \tau_{\text{high}}]$ is set per dataset according to its dimension count $K$. All experiments are conducted on a single NVIDIA A6000 GPU.

% \subsection{Overall Performance}
% As shown in \ref{tab:main}, \textsc{ClozeRec} achieves the best performance on the vast majority of metrics across all three datasets.
% On MovieLens, it surpasses all baselines on every metric, improving NDCG@10 and HR@1 over the strongest baseline by notable margins.
% On Amazon Books and Yelp, \textsc{ClozeRec} again attains the best results on NDCG@10, HR@1, and HR@3. We attribute these gains to two factors: the distilled template base provides comprehensive attribute coverage, while the learned policy tailors a personalized subset to each user, yielding profiles that are both expressive and well-aligned with the downstream task.

% The only exceptions are NDCG@5 on Amazon Books and Yelp, where the free-form method LettinGO is marginally higher.
% This is expected: LettinGO generates unconstrained free-form profiles via costly per-user autoregressive decoding, trading efficiency for a slight edge on top-ranked items.
% In contrast, \textsc{ClozeRec} matches or exceeds it on all deeper ranking metrics (NDCG@10, HR@1, HR@3) while instantiating profiles through lightweight template filling. Crucially, this accuracy is achieved at a fraction of the computational cost: as detailed in \ref{tab:efficiency}, \textsc{ClozeRec} reduces both training and inference cost by a large margin relative to free-form profiling methods, making it far more practical at the scale of real-world recommendation.

\subsection{Overall Performance}
As shown in Table~\ref{tab:main}, \textsc{ClozeRec} attains the best results on most metrics across all three datasets under both backbones, outperforming both prompt-based profilers and methods that train the generator with downstream feedback, and leading on HR@3, NDCG@3, NDCG@5 and NDCG@10 almost everywhere. The only exceptions are HR@5, where PURE edges ahead on Yelp under Qwen3-4B and on MovieLens and Amazon Books under Gemma3-4B. PURE benefits from the richer supervision in raw review text, which gives it a slight advantage at this shallow cutoff. However, every new review triggers a fresh extract–summarize–update cycle over an ever-growing profile, making inference costly. The remaining exceptions come from LettinGO and LangPTune-RLSO, whereas \textsc{ClozeRec} nonetheless leads on all deeper ranking metrics at a fraction of the cost. These gains stem from the distilled template base, which provides comprehensive dimension coverage, and the learned policy, which tailors a personalized subset to each user, yielding profiles that are both compact and aligned with the downstream task.

% \textsc{ClozeRec} nonetheless leads on every metric that rewards placing the target near the top rather than merely within the top five.

\begin{table*}[t]
\centering
\resizebox{\textwidth}{!}{%
\begin{tabular}{l l ccccc ccccc ccccc}
\toprule
\multirow{2}{*}{\textbf{Backbone}} 
& \multirow{2}{*}{\textbf{Model}} 
& \multicolumn{5}{c}{\textbf{MovieLens}} 
& \multicolumn{5}{c}{\textbf{Amazon Books}} 
& \multicolumn{5}{c}{\textbf{Yelp}} \\
\cmidrule(lr){3-7} \cmidrule(lr){8-12} \cmidrule(lr){13-17}
& 
& HR@3 & HR@5 & N@3 & N@5 & N@10
& HR@3 & HR@5 & N@3 & N@5 & N@10
& HR@3 & HR@5 & N@3 & N@5 & N@10 \\
\midrule
\multirow{8}{*}{\shortstack[l]{Qwen3-4B-\\Instruct-2507}}
& APG4Recsim
& 0.4563 & 0.6581 & 0.3412 & 0.4242 & 0.5346
& 0.4715 & 0.6550 & 0.3652 & 0.4405 & 0.5520
& 0.3929 & 0.6081 & 0.2912 & 0.3791 & 0.5052 \\
& DUET
& 0.4445 & 0.6674 & 0.3366 & 0.4282 & 0.5353
& 0.4588 & 0.7020 & 0.3490 & 0.4489 & 0.5463
& 0.4280 & 0.6697 & 0.3114 & 0.4104 & 0.5189 \\
& LettinGO
& 0.4493 & 0.6671 & 0.3303 & 0.4197 & 0.5268
& 0.4830 & 0.7190 & 0.3595 & 0.4563 & 0.5485
& 0.4166 & \textbf{0.6493} & 0.3035 & 0.3987 & 0.5132 \\
& PALR
& 0.3791 & 0.5524 & 0.2994 & 0.3702 & 0.5131
& 0.3238 & 0.5216 & 0.2346 & 0.3159 & 0.4692
& 0.3531 & 0.5374 & 0.2703 & 0.3458 & 0.4935 \\
& PURE
& 0.4670 & 0.6646 & 0.3497 & 0.4307 & 0.5390
& 0.5085 & 0.7120 & 0.3928 & 0.4762 & 0.5803
& 0.4469 & 0.6777 & 0.3263 & 0.4204 & 0.5261 \\
& UPR
& 0.4580 & 0.6522 & 0.3495 & 0.4290 & 0.5408 
& 0.5039 & 0.7297 & 0.3818 & 0.4743 & 0.5622
& 0.4256 & 0.6706 & 0.3132 & 0.4136 & 0.5206 \\
& LangPTune-RLSO
& 0.4464 & 0.6519 & 0.3360 & 0.4204 & 0.5322
& 0.4661 & 0.7062 & 0.3533 & 0.4521 & 0.5479
& 0.3976 & 0.6521 & 0.2894 & 0.3936 & 0.5073 \\
\cmidrule(lr){2-17}
& \textbf{\textsc{ClozeRec}}
& \textbf{0.5293} & 0.7001 & \textbf{0.4177} & \textbf{0.4879} & \textbf{0.5843}
& \textbf{0.5594} & 0.7371 & \textbf{0.4377} & 0.5107 & \textbf{0.5961}
& \textbf{0.4488} & 0.6488 & \textbf{0.3378} & 0.4232 & \textbf{0.5348} \\
\midrule
\multirow{8}{*}{\shortstack[l]{Gemma3-4B-\\Instruct}}
& APG4Recsim
& 0.3058 & 0.4250 & 0.2180 & 0.2973 & 0.4566 
& 0.3130 & 0.4503 & 0.2245 & 0.3073 & 0.4617 
& 0.3123 & 0.5033 & 0.2188 & 0.2968 & 0.4553\\
& DUET
& 0.4011 & 0.6175 & 0.2904 & 0.3792 & 0.5024
& 0.2995 & 0.5266 & 0.2142 & 0.3067 & 0.4605
& 0.3611 & 0.6275 & 0.2469 & 0.3573 & 0.4777 \\
& LettinGO
& 0.3600 & 0.6050 & 0.2658 & 0.3643 & 0.4995
& 0.4350 & 0.6300 & 0.3296 & 0.4097 & 0.5340
& 0.3250 & 0.5700 & 0.2449 & 0.3452 & 0.4875 \\
& PALR
& 0.4216 & 0.6057 & 0.3171 & 0.3923 & 0.5181
& 0.3304 & 0.5274 & 0.2396 & 0.3203 & 0.4714
& 0.3294 & 0.5275 & 0.2470 & 0.3285 & 0.4795 \\
& PURE
& 0.4157 & 0.6350 & 0.3073 & 0.3971 & 0.5149
& 0.3766 & 0.6692 & 0.2650 & 0.3846 & 0.4931
& 0.3597 & 0.6360 & 0.2495 & 0.3627 & 0.4823 \\
& UPR
& 0.3734 & 0.5716 & 0.2733 & 0.3539 & 0.4909 
& 0.3805 & 0.5810 & 0.2862 & 0.3679 & 0.5024 
& 0.3706 & 0.5640 & 0.2704 & 0.3487 & 0.4886 \\
& LangPTune-RLSO
& 0.4160 & 0.6079 & 0.3044 & 0.3828 & 0.5081
& 0.4769 & 0.7089 & 0.3397 & 0.4350 & 0.5300
& 0.3976 & 0.6474 & 0.2819 & 0.3841 & 0.4988 \\
\cmidrule(lr){2-17}
& \textbf{\textsc{ClozeRec}}
& 0.4278 & 0.6141 & 0.3234 & 0.3995 & 0.5239
& 0.4495 & 0.6187 & \textbf{0.3533} & 0.4225 & \textbf{0.5450}
& 0.4199 & 0.6085 & 0.3136 & 0.3906 & 0.5155 \\
\bottomrule
\end{tabular}%
}
\caption{Performance comparison on three datasets with different LLM backbones.}
\label{tab:main}
\end{table*}
\subsection{Ablation on Dimension Selection Strategies}
\label{sec:ablation_mask}
To isolate the contribution of personalized dimension selection,
we compare \textsc{ClozeRec} with four non-learned dimension selection
strategies in Table~\ref{tab:mask_ablation}. Without any profile
information (\textit{Empty}), the ranker performs substantially
worse, confirming that template-based profiles provide useful
recommendation signals. Among the alternative strategies,
\textit{All}, \textit{Random}, and \textit{Global\_best} achieve
broadly comparable performance despite differing in both the number
and identity of the selected dimensions. In particular, \textit{Global\_best}, which applies a single training-optimal subset to every user, provides no consistent advantage over \textit{Random}. This suggests that a globally shared subset cannot adequately capture heterogeneous user preferences. \textsc{ClozeRec} outperforms all four strategies on both reported metrics across the three datasets, demonstrating that the improvements arise from informed, user-specific selection rather than from any particular fixed configuration. We report HR@5 and NDCG@5 here for space with the remaining metrics in the same trend given in the Appendix.

% \textsc{ClozeRec} achieves the best results on all reported metrics for MovieLens and Amazon Books. By adaptively selecting dimensions for each user, it consistently outperforms empty, exhaustive, random, and globally fixed masks, demonstrating that the improvements arise from informed, user-specific selection rather than from any particular fixed configuration. 
% Single-column table: 9 pt text, default row spacing; no scaling.
% Each cell contains HR@5/N@5/number of selected dimensions.
% Leading zeros are omitted; all four decimal places are retained.
% \begin{table}[!t]
% \centering
% \begingroup
% \small
% \setlength{\tabcolsep}{1mm}
% \begin{tabular}{@{}lccc@{}}
% \toprule
% \textbf{Strategy} & \textbf{MovieLens} & \textbf{Amazon Books} & \textbf{Yelp} \\
% \midrule
% Empty & .5003/.2942/0 & .5046/.2942/0 & .4981/.2865/0 \\
% All & .6457/.4340/15 & .7028/.4744/20 & .5919/.3763/18 \\
% Random & .6646/.4449/6\textsuperscript{*} & .6981/.4674/10\textsuperscript{*} & .6455/.4171/12\textsuperscript{*} \\
% Global-best & .6677/.4478/8 & .6862/.4616/8 & .6166/.3813/4 \\
% \textbf{\textsc{ClozeRec}} & \textbf{.7001}/\textbf{.4879}/7\textsuperscript{*} & \textbf{.7371}/\textbf{.5107}/9\textsuperscript{*} & \textbf{.6488}/\textbf{.4232}/13\textsuperscript{*} \\
% \bottomrule
% \end{tabular}
% \par
% \endgroup
% \caption{Selection ablation: HR@5/N@5/\#Dim (selected dimensions); \textsuperscript{*}: mode for variable-size subsets.}
% \label{tab:mask_ablation}
% \end{table}

\begin{table}[!t]
\centering
\scriptsize
\setlength{\tabcolsep}{0.9pt}
\renewcommand{\arraystretch}{0.92}
\resizebox{\columnwidth}{!}{%
\begin{tabular}{l ccc ccc ccc}
\toprule
\multirow{2}{*}{\textbf{Strategy}}
& \multicolumn{3}{c}{\textbf{MovieLens}}
& \multicolumn{3}{c}{\textbf{Amazon Books}}
& \multicolumn{3}{c}{\textbf{Yelp}} \\
\cmidrule(lr){2-4}
\cmidrule(lr){5-7}
\cmidrule(lr){8-10}

& \textbf{HR@5}
& \textbf{N@5}
& \textbf{\#Dim}
& \textbf{HR@5}
& \textbf{N@5}
& \textbf{\#Dim}
& \textbf{HR@5}
& \textbf{N@5}
& \textbf{\#Dim} \\
\midrule

Empty
& 0.5003 & 0.2942 & 0
& 0.5046 & 0.2942 & 0
& 0.4981 & 0.2865 & 0 \\

All
& 0.6457 & 0.4340 & 15
& 0.7028 & 0.4744 & 20
& 0.5919 & 0.3763 & 18 \\

Random
& 0.6646 & 0.4449 & $6^{*}$
& 0.6981 & 0.4674 & $10^{*}$
& 0.6455 & 0.4171 & $12^{*}$ \\

Global-best
& 0.6677 & 0.4478 & 8
& 0.6862 & 0.4616 & 8
& 0.6166 & 0.3813 & 4 \\
\midrule
\textbf{\textsc{ClozeRec}}
& \textbf{0.7001} & \textbf{0.4879} & $7^{*}$
& \textbf{0.7371} & \textbf{0.5107} & $9^{*}$
& \textbf{0.6488} & \textbf{0.4232} & $13^{*}$ \\

\bottomrule
\end{tabular}%
}
\caption{Ablation study of dimension selection strategies.
\#Dim denotes the number of selected profile dimensions.
For user-varying mask sizes, $^{*}$ marks the most frequent value.}
\label{tab:mask_ablation}
\end{table}

\begin{table}[!t]
\centering
\small
\setlength{\tabcolsep}{2.2pt}
\renewcommand{\arraystretch}{0.95}

\resizebox{\columnwidth}{!}{%
\begin{tabular}{l c c c c c}
\toprule
\textbf{Metric}
& \textbf{DUET}$^\dagger$
& \textbf{LettinGO}$^\dagger$
& \textbf{LangPTune}$^\dagger$
& \shortstack{\textbf{\textsc{ClozeRec}}\\\textbf{w/o tree}}
& \textbf{\textsc{ClozeRec}} \\
\midrule

\multicolumn{6}{l}{\textit{Training Efficiency}} \\
\# Params
& 4B
& 4B
& 377.5M
& \textbf{1.97M}
& \textbf{1.97M}\\

Group size
& 2
& 1
& 2
& 32
& 32 \\

AR tok/rollout
& 153
& 0
& 512
& \textbf{0}
& \textbf{0} \\

Time/user (s)
& 11.52
& 9.66
& 8.43
& 3.10
& \textbf{0.57} \\

Wall-clock (min)
& 153.8
& 257.7
& 1{,}403
& 8.4
& \textbf{0.94} \\

Peak HBM/GPU (GB)
& 45.4
& 44.5
& 34.7
& \textbf{13.5}
& 13.7 \\

\midrule
\multicolumn{6}{l}{\textit{Inference Efficiency}} \\

AR tok/user
& 185.5
& 1{,}713
& 512
& \textbf{85}
& \textbf{85} \\

Latency/user (s)
& 7.12
& 25--29
& 22.6
& 7.78
& \textbf{6.56} \\

\bottomrule
\end{tabular}%
}
\caption{Training and inference efficiency on Amazon Books. Training measurements cover only online optimization and exclude offline preprocessing. Wall-clock time is measured over 100 optimization steps. Peak HBM is reported per GPU. $^\dagger$ denotes methods requiring two GPUs.}
\label{tab:efficiency}
\end{table}
\begin{table*}[t]
\centering
\begingroup
\small
\begin{tabularx}{\textwidth}{@{}Y@{}}
\toprule
\textbf{Method (words)} / \textbf{Abbreviated profile}\hfill \textbf{Target:} ``The Justice of Kings'' (debut grimdark political fantasy; GT: \textbf{like}) \\
\midrule
\textbf{LangPTune-RLSO}\ (198 total; 92 shown)\enspace
The user enjoys \cov{science fiction and fantasy}, particularly
\cov{strong action and well-developed worlds}.
\wrong{They consistently rate books in the 4.0 range, indicating
solid enjoyment but not a ``must-read'' level\ELID}
They prefer \cov{military operations, space battles, and strategic
conflict} and a \cov{fast pace}.
\useless{While action is important, the user also values
well-developed characters\ELID}
Invested in \dropcov{established series and continuity}, including
Dark Age and \wrong{Imperial Marines}.
\wrong{They appreciate signed copies because several books were won
through giveaways\ELID}
\useless{This suggests they value author connection\ELID} \\
\hline
\textbf{LettinGO}\ (1,016 total; 95 shown)\enspace
The user strongly prefers \cov{science fiction and fantasy},
especially \cov{space opera, military conflict, action-driven plots,
and detailed world-building}.
Science fiction appears in over 30 entries, while fantasy appears in
\wrong{15+ entries}.
\useless{Key subgenre interests include space opera, military and war
themes, epic world-building\ELID}
They prefer \cov{epic settings, militarized futures, fast pacing, and
high-stakes conflict}.
\useless{What the user dislikes and the inferred rule suggest a
preference for dynamic plots\ELID}
Repeatedly engages with \dropcov{established series}, including Star
Carrier and \wrong{The Revenger Series}.
Rules assign \wrong{a debut author a neutral prediction}.
\useless{Prediction confidence is 85--90\%\ELID} \\
\hline
\textbf{\textsc{ClozeRec}}\ (155 total; 62 slot-fill words shown)\enspace
\ELID{}
\cov{science fiction and fantasy with military action};
\cov{space warfare, technological transcendence, and supernatural
conflict};
strict, consistently high ratings;
\cov{logical worldbuilding and scientific plausibility};
\cov{fast, relentless, and action-driven with minimal downtime};
\cov{gritty, immersive, and morally complex with high stakes};
\cov{high-stakes action and immersive worldbuilding};
survival, rebellion, and technological transcendence;
diverse, morally ambiguous characters.
\ELID{} \\
\bottomrule
\end{tabularx}
\par
\endgroup
\caption{%
\textbf{Qualitative comparison for the same user and target.}
Underlined spans indicate overlapping coverage across methods;
\textit{italicized spans} contradict the ground truth or the user's history.
Bold spans marked with $\dagger$ denote valid information covered by
free-form profiles but omitted by \textsc{ClozeRec}; spans marked with
$\ddagger$ denote low-value or redundant content.
Bracketed ellipses (\ELID) indicate omitted content, including truncated
spans and repeated template prefixes(``The user's preferred X is
\ldots'').%
}
% \caption{Profiles for the same user and target. Underlining: shared coverage; italics: contradictions to ground truth/history; bold $\dagger$: valid free-form content omitted by \textsc{ClozeRec}; $\ddagger$: low-value/redundant content; \ELID{}: omitted text.}
\label{tab:profile_comparison}
\end{table*}

\subsection{Efficiency Analysis}
\label{sec:efficiency}
Table~\ref{tab:efficiency} compares training and inference efficiency on Amazon Books, with training costs limited to online optimization. Since the only trainable component is a lightweight MLP policy (1.97M parameters), \textsc{ClozeRec} never backpropagates through a 4B LLM, cutting per-GPU memory from 17--45 GB across two GPUs to under 14 GB on a single one.
Both \textsc{ClozeRec} and LettinGO avoid autoregressively generating tokens(AR tokens) during training by precomputing profile content offline, yet LettinGO still needs 258 minutes of wall-clock time because it optimizes the full 4B LLM through DPO, whereas \textsc{ClozeRec} completes 100 steps in 56.5s, a $274\times$ speedup, since only the dimension-selection policy is updated. Against the fastest baseline (DUET, 154 min), \textsc{ClozeRec} is over $163\times$ faster despite sampling $16\times$ more rollouts per user ($B{=}32$ vs.\ 2).
Even without tree attention, \textsc{ClozeRec} (w/o tree) trains in
8.4 minutes, already an order of magnitude faster than all baselines, and tree attention amplifies this by a further $\sim$$9\times$ (8.4 $\to$ 0.94 min) by eliminating redundant prefix computation across rollouts. At inference, \textsc{ClozeRec} decodes only 85 AR tokens per user, reducing latency to 6.6s and yielding a $3.4\times$ speedup over the fastest baseline.
\subsection{Hyperparameter Analysis}
\label{hyper}
\subsubsection{Effect of the Range Penalty Weight}
\begin{figure}[t]
    \centering
    \begin{subfigure}[t]{0.46\linewidth}
        \centering
        \includegraphics[
            width=\linewidth,
            trim=2 2 2 2,
            clip
        ]{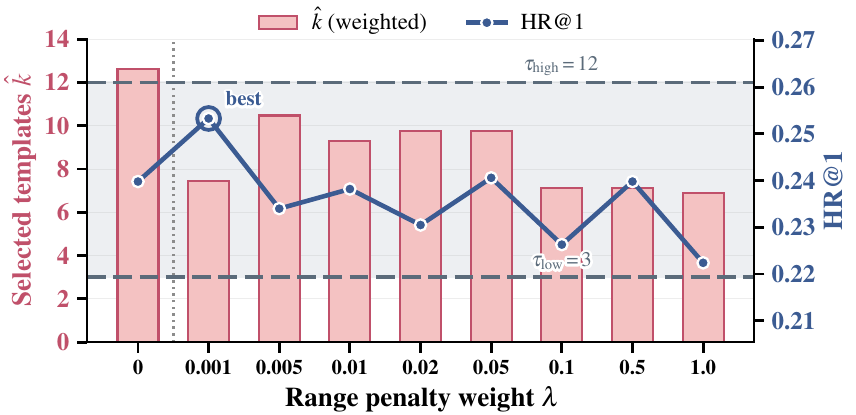}
        \caption{Amazon Books}
        \label{fig:lambda_amazon}
    \end{subfigure}
    \hspace{0.005\linewidth}
    \begin{subfigure}[t]{0.46\linewidth}
        \centering
        \includegraphics[
            width=\linewidth,
            trim=2 2 2 2,
            clip
        ]{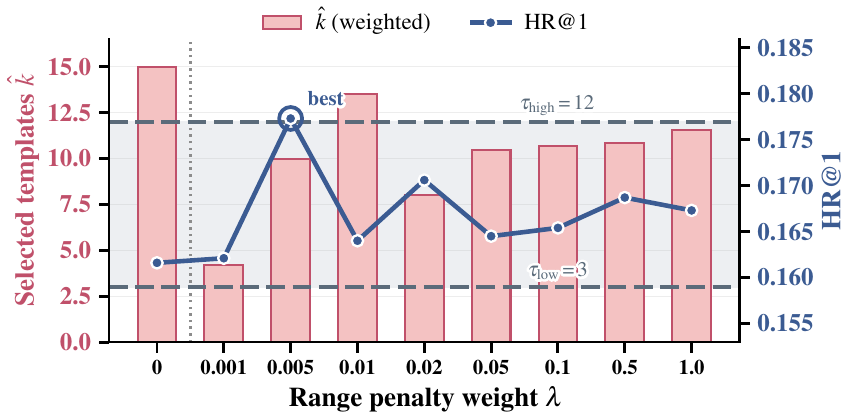}
        \caption{Yelp}
        \label{fig:lambda_yelp}
    \end{subfigure}
        \caption{Effect of the range penalty weight $\lambda$ on two datasets. Bars on the left axis show the number of selected dimensions $k$, while the line on the right axis shows HR@1.}
    % Without the penalty ($\lambda=0$), $k$ exceeds the target range.
    % Applying the penalty brings $k$ into the desired range while improving
    % HR@1, with stable performance across a broad range of $\lambda$.}
    \label{fig:lambda}
\end{figure}

We study how the range penalty weight $\lambda$ in Eq.\ref{eq:reward}, which penalizes the number of selected dimensions $\hat{k}$, affects both accuracy and profile size. Fig. \ref{fig:lambda} shows the range penalty is essential. With $\lambda{=}0$, $\hat{k}$ grows beyond the upper bound (to $12.6$ on Amazon Books and $15.0$ on Yelp), yet this unconstrained growth does not yield the best accuracy. Once the penalty is active, $\hat{k}$ is consistently pulled into the target range while HR@1 improves, rising by up to $5.6\%$ on Amazon Books ($\lambda{=}0.001$) and $9.7\%$ on Yelp ($\lambda{=}0.005$) over the unpenalized setting. The range penalty thus acts as a regularizer, pruning redundant templates that the unpenalized policy would otherwise select and yielding more compact, better-aligned profiles.
% Second, \textsc{ClozeRec} is robust to the exact value of $\lambda$.
% As $\lambda$ varies over three orders of magnitude, $n$ stays within the target range and HR@1 remains within a narrow band on both datasets, without any sharp degradation.
% Thus $\lambda$ does not require careful per-dataset tuning: we adopt a single value $\lambda{=}0.005$ in all main experiments, which is optimal on Yelp and near-optimal on Amazon Books, confirming that a fixed, moderate penalty weight transfers well across domains.

% \begin{figure}[t]
%     \centering
%     \begin{subfigure}{0.45\linewidth}
%         \centering
%         \includegraphics[width=\linewidth]{Figures/lambda.pdf}
%         \caption{Amazon Books}
%         \label{fig:lambda_amazon}
%     \end{subfigure}
%     \hfill
%     \begin{subfigure}{0.45\linewidth}
%         \centering
%         \includegraphics[width=\linewidth]{Figures/lambda_yelp.pdf}
%         \caption{Yelp}
%         \label{fig:lambda_yelp}
%     \end{subfigure}
%     \caption{Effect of the range penalty weight $\lambda$ on two datasets. Bars (left axis) show the number of selected templates $k$; the line (right axis) shows HR@1. The shaded band marks the target range $[K_{\mathrm{low}}, K_{\mathrm{high}}]{=}[3,12]$. Without the penalty ($\lambda{=}0$), $k$ exceeds the range; activating it pulls $k$ into the range while improving HR@1, and performance stays stable across a wide range of $\lambda$.}
%     \label{fig:lambda}
% \end{figure}

\begin{figure}[!t]
    \centering
    \includegraphics[
        width=\columnwidth,
        trim=35 10 25 10,
        clip
    ]{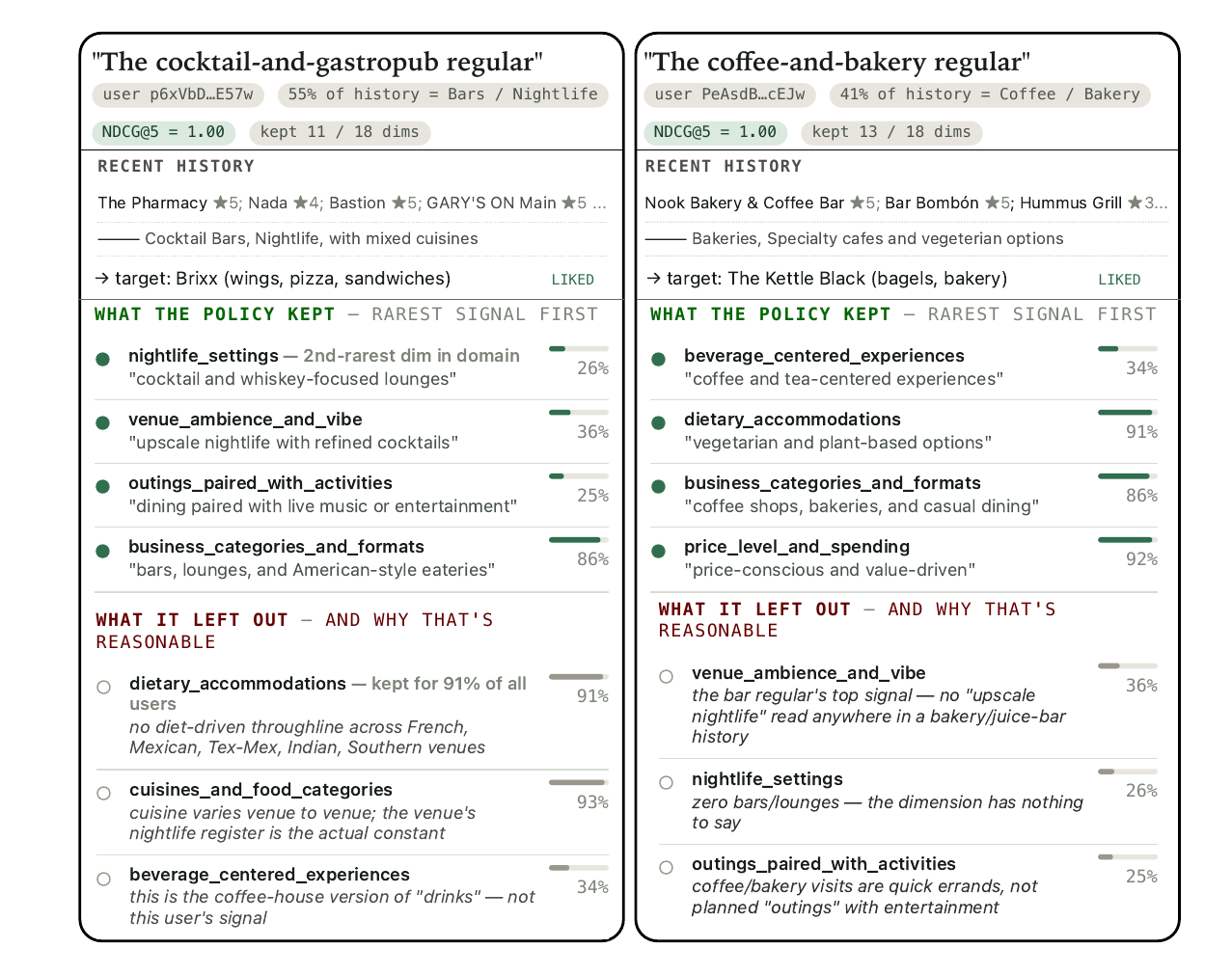}
    % \vspace{-0.4em}
    \caption{\textbf{Case study on Yelp.} For each user, we show four representative kept dimensions and three representative dropped dimensions out of 18 total; percentages denote the base rate at which each dimension is selected across all test users.}
    \label{fig:yelp_case}
    % \vspace{-0.5em}
    \label{fig:case_yelp}
\end{figure}
\subsection{Does the Policy Learn Genuine Personalization?}
\begin{figure}[!t]
    \centering
    \includegraphics[width=\linewidth, trim=5 2 5 2,
            clip]{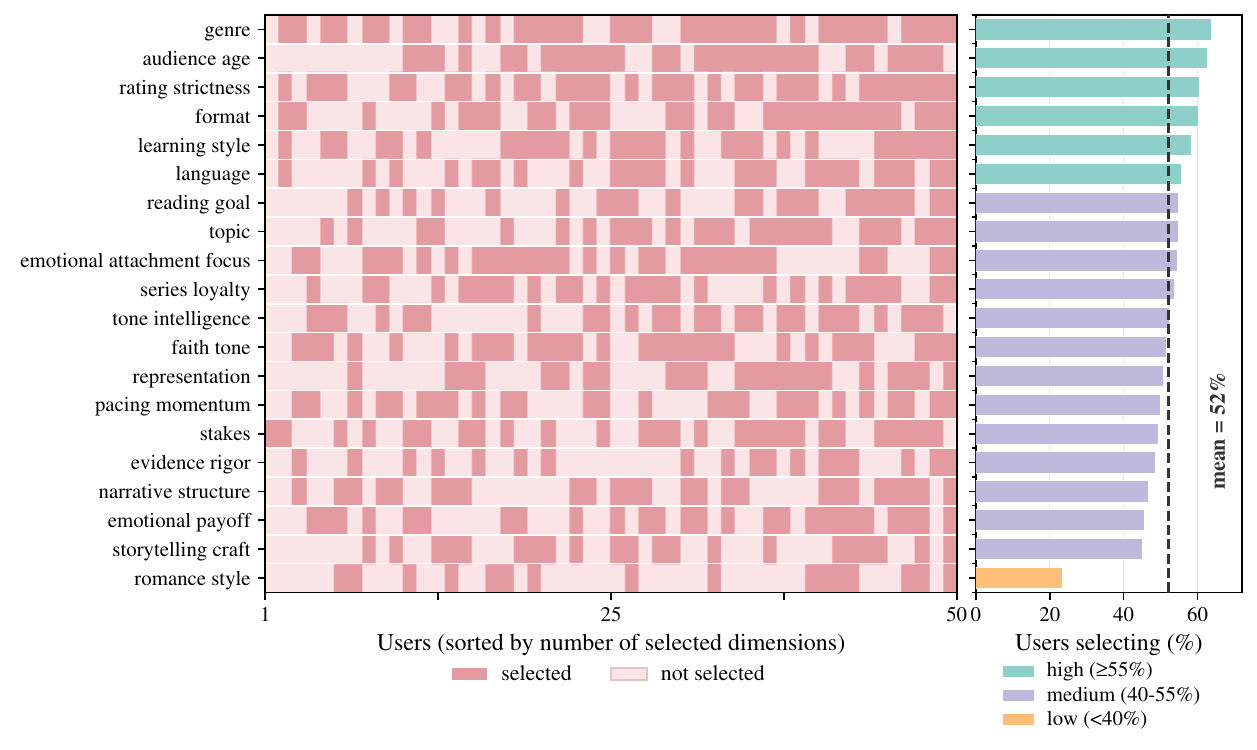}
    \caption{ClozeRec learns personalized, non-degenerate selections on Amazon Books. Left: selected dimensions per user for $50$ users.
    Right: per-dimension selection frequency.}
    \label{fig:personalization}
\end{figure}

A natural concern is that the selection policy might collapse to a fixed dimension subset for all users, which would make ``personalized'' selection illusory. We examine the selected subsets of all $2{,}594$ test users on Amazon Books ($K{=}20$). As shown in the right of Figure~\ref{fig:personalization}, every dimension is selected by $23\%$ -- $64\%$ of users: no dimension is chosen by all users or ignored by all, indicating that the policy actively discriminates among users rather than defaulting to a fixed set. The left side visualizes the selections of a representative sample of users, which form scattered, user-specific patterns rather than the vertical stripes that a collapsed policy would produce. Quantitatively, $2{,}589$ of the $2{,}594$ users ($99.8\%$) receive a \emph{unique} dimension subset, and the most frequent subset is shared by only two users. Together with varying per-user subset sizes (mean $10.4$, ranging from $1$ to $17$), these results confirm that \textsc{ClozeRec} produces genuinely personalized profiles rather than a degenerate shared template.
% \begin{figure}[!t]
%     \centering

%     \begin{subfigure}{0.98\linewidth}
%         \centering
%         \includegraphics[
%             width=\linewidth,
%             trim=6 6 6 22,
%             clip
%         ]{Figures/dim_freq.pdf}
%         \caption{Per-dimension selection frequency}
%         \label{fig:dim_freq}
%     \end{subfigure}

%     \begin{subfigure}{0.98\linewidth}
%         \centering
%         \includegraphics[
%             width=\linewidth,
%             trim=6 5 6 18,
%             clip
%         ]{Figures/dim_heatmap.pdf}
%         \caption{Selected dimensions per user for $50$ sample users}
%         \label{fig:dim_heatmap}
%     \end{subfigure}

%     \vspace{-0.5em}
%     \caption{ClozeRec learns personalized, non-degenerate selections on Amazon Books.}
    % (a) Every dimension is selected by $23\%$--$64\%$ of users; none is universally chosen or ignored.
    % (b) Selected dimensions for a representative sample of $50$ users, sorted by the number of selected dimensions, exhibit scattered user-specific patterns rather than a shared fixed subset.
%     \label{fig:personalization}
% \end{figure}

\subsection{Does the Policy Actually Read the User?}
Figure~\ref{fig:case_yelp} presents two Yelp users with contrasting preferences.
% The left user frequents cocktail bars and gastropubs, the right coffee shops and bakeries; \textsc{ClozeRec} selects 11 and 13 of 18 dimensions respectively, both achieving NDCG@5 = 1.0.
The selections diverge exactly where the histories do: the bar regular retains nightlife- and ambience-related dimensions that the bakery regular drops, and vice versa for beverage- and dietary-related ones. Notably, dimensions kept by nearly all other users are dropped for the bar regular, confirming that the policy learns fine-grained selection grounded in individual behavior rather than a popularity-driven template.
% Figure~\ref{fig:case_yelp} presents two Yelp users with contrasting preferences to illustrate how the trained policy tailors dimension selection. The left user frequents cocktail bars and gastropubs (55\% of
% history), while the right user favors coffee shops and bakeries (41\% of history); ClozeRec selects 11 and 13 out of 18 dimensions respectively, both achieving NDCG@5 = 1.0.

% The bar regular retains \texttt{nightlife\_settings} (26\% base rate) and \texttt{venue\_ambience\_and\_vibe} (36\%), which align with the user's history, whereas the bakery
% regular drops both, as neither bars nor upscale venues appear in a coffee-and-bakery history. The reverse holds for \texttt{beverage\_centered\_experiences} (34\%) and \texttt{dietary\_accommodations} (91\%), which the bakery regular keeps to reflect coffee-centric habits and vegetarian inclinations but the
% bar regular discards, since no consistent dietary signal emerges from a history covering diverse cuisines. Notably, \texttt{dietary\_accommodations} and \texttt{cuisines\_and\_food\_categories} (93\%) are kept by the vast majority of users yet dropped specifically for the bar regular, confirming that the policy learns personalized, fine-grained selection grounded in each user's behavioral patterns rather than applying a popularity-driven template.

\subsection{Does the Policy Generate Useful User Profiles?}
Table~\ref{tab:profile_comparison} qualitatively compares profiles generated for the same Amazon Books user. The two free-form baselines produce far longer descriptions, with \textbf{LangPTune-RLSO} generating 198 words and \textbf{LettinGO} generating 1,016 words, while introducing redundant statements and several claims that contradict the observed interaction history. In contrast, \textsc{ClozeRec} constructs a 100-word profile from 13 selected dimensions, of which only 81 slot-filling words require autoregressive generation, yet still captures the signals most relevant to the held-out target. Notably, the policy drops \emph{established-series preference} here because the target is the debut of a new series, which illustrates that the personalized dimension selection can suppress valid but target-irrelevant information. Full uncondensed profiles are provided in the Appendix.

\section{Conclusion}
We presented ClozeRec, which replaces free-form user-profile generation with personalized selection and filling of reusable cloze templates. By reusing shared prompt prefixes across policy rollouts, ClozeRec reduces profiling cost while retaining user-specific preferences. Experiments on three datasets demonstrate consistent ranking improvements and substantial gains in training and inference efficiency.

\bibliography{aaai2027}

\clearpage
\appendix

\input{appendix.tex}


\end{document}

%% file: appendix.tex
\setcounter{secnumdepth}{0} %May be changed to 1 or 2 if section numbers are desired.

\definecolor{cgenre}{HTML}{2c5a86}
\definecolor{ctheme}{HTML}{6b4a95}
\definecolor{ccraft}{HTML}{8a6a2f}
\definecolor{ctone}{HTML}{a34a2c}
\definecolor{csent}{HTML}{52626f}
\definecolor{cseries}{HTML}{2d7a72}
\definecolor{cwrong}{HTML}{a83f2b}
\definecolor{cgray}{HTML}{7c8479}
% \definecolor{crowhead}{HTML}{f3f1ea}

% ---- category macros: every retained word is wrapped in exactly one ------
\newcommand{\GEN}[1]{\textcolor{cgenre}{\textbf{#1}}}   % genre / domain
\newcommand{\THM}[1]{\textcolor{ctheme}{\textbf{#1}}}   % theme / setting
\newcommand{\CRA}[1]{\textcolor{ccraft}{\textbf{#1}}}   % craft / grounding
\newcommand{\TON}[1]{\textcolor{ctone}{\textbf{#1}}}    % tone / stakes (target-relevant)
\newcommand{\SEN}[1]{\textcolor{csent}{\textbf{#1}}}    % sentiment framing
\newcommand{\SER}[1]{\textcolor{cseries}{\textbf{#1}}}  % series engagement
\newcommand{\RED}[1]{\textcolor{cgray}{\textit{#1}}}    % shown, but low-value / redundant
\newcommand{\WRONG}[1]{\textcolor{cwrong}{\underline{#1}}} % contradicts ground truth
\newcommand{\GT}[1]{\textcolor{cwrong}{\scriptsize(actual: #1)}}   % inline ground-truth correction

\newcolumntype{Y}{>{\raggedright\arraybackslash\footnotesize}X}

% \begin{document}
\section{Appendix}
\subsection{Tables}
Table \ref{tab:hyper} is the summary of hyperparameters of GRPO policy. Table \ref{tab:mask_ablation} shows the full metrics of ablation on dimension selection strategies.

\subsection{Datasets}
We evaluate on three public benchmarks from distinct
domains: MovieLens\footnote{https://grouplens.org/datasets/movielens/}, Amazon Books\footnote{https://amazon-reviews-2023.github.io/}, and Yelp\footnote{https://www.yelp.com/dataset}. We retain users with at least $40$ interactions and split them $8{:}1{:}1$ at the user level, and compute GRPO rewards on $500$ held-out validation users. 
For each user, the held-out positive is an item rated $\geq 4$, and the remaining interactions form the history. Each ranking instance contains $10$ candidates, pairing the positive with negatives sampled from a global item pool that excludes the user's interacted items, mixing
category-matched and randomly drawn negatives, with the positive placed at a random position to avoid position bias.

\begin{figure*}[t]
    \centering
    \begin{subfigure}{0.49\linewidth}
        \centering
        \includegraphics[width=\linewidth, trim=35 10 25 10,
        clip]{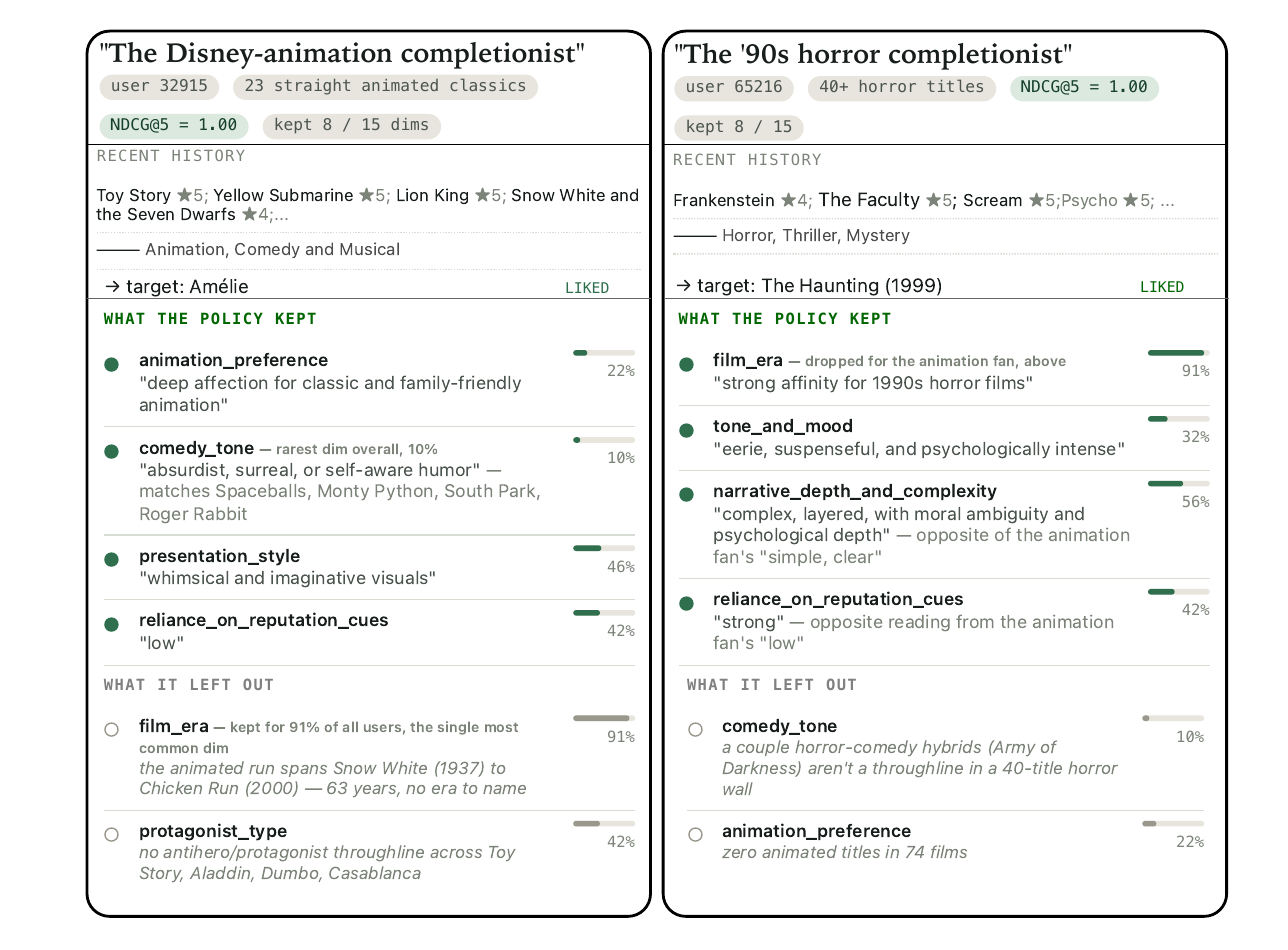}
        \caption{Movielens}
        \label{fig:case_movielens}
    \end{subfigure}
    \hfill
    \begin{subfigure}{0.49\linewidth}
        \centering
        \includegraphics[width=\linewidth, trim=7 7 10 10,
        clip]{Figures/yelp_case_big.pdf}
        \caption{Yelp}
        \label{fig:case_yelp}
    \end{subfigure}
    \caption{\textbf{Case Studies on Movielens and Yelp}}
    \label{fig:lambda}
\end{figure*}

\subsection{Does the Policy Actually Read the User?}
Figure~\ref{fig:lambda} presents case studies on MovieLens and Yelp, illustrating how the learned policy composes distinct profiles for users with different behavioral patterns. Across both domains, the selected subsets diverge exactly where the histories do, and the policy readily discards dimensions that are near-universal among other users when they carry no signal for the individual at hand.

Figure~\ref{fig:case_movielens} contrasts two MovieLens users. The left user has an unbroken run of 23 animated classics, the right over 40 horror titles; \textsc{ClozeRec} keeps 8 of 15 dimensions for both, yet the two subsets differ substantially. The animation fan retains \texttt{animation\_preference} and \texttt{comedy\_tone} --- the latter the rarest dimension in the domain, selected for only 10\% of users --- while dropping \texttt{film\_era} despite it being kept for 91\% of all users, since a run spanning 1937 to 2000 has no era to name. The horror fan shows the exact reverse, keeping \texttt{film\_era} to capture a 1990s concentration and discarding both animation and comedy dimensions, which find no support in a history of 74 films without a single animated title. Most tellingly, \texttt{reliance\_on\_reputation\_cues} is retained for both users but instantiated with opposite values, ``low'' versus ``strong'', showing that selection and slot filling jointly adapt: the same dimension can serve two users while carrying contradictory content.
These patterns confirm that the policy grounds its decisions in each user's actual history rather than in dimension popularity, dropping even near-universal dimensions when they carry no signal.

Figure~\ref{fig:case_yelp} presents two Yelp users with contrasting preferences to illustrate how the trained policy tailors dimension selection. The left user frequents cocktail bars and gastropubs (55\% of
history), while the right user favors coffee shops and bakeries (41\% of history); ClozeRec selects 11 and 13 out of 18 dimensions respectively, both achieving NDCG@5 = 1.0.

The bar regular retains \texttt{nightlife\_settings} (26\% base rate) and \texttt{venue\_ambience\_and\_vibe} (36\%), which align with the user's history, whereas the bakery
regular drops both, as neither bars nor upscale venues appear in a coffee-and-bakery history. The reverse holds for \texttt{beverage\_centered\_experiences} (34\%) and \texttt{dietary\_accommodations} (91\%), which the bakery regular keeps to reflect coffee-centric habits and vegetarian inclinations but the
bar regular discards, since no consistent dietary signal emerges from a history covering diverse cuisines. Notably, \texttt{dietary\_accommodations} and \texttt{cuisines\_and\_food\_categories} (93\%) are kept by the vast majority of users yet dropped specifically for the bar regular, confirming that the policy learns personalized, fine-grained selection grounded in each user's behavioral patterns rather than applying a popularity-driven template.

% \begin{figure}[!t]
%     \centering
%     \includegraphics[
%         width=\columnwidth,
%         trim=35 10 25 10,
%         clip
%     ]{Figures/yelp_case_big.pdf}
%     \vspace{-0.4em}
%     \caption{\textbf{Case study on Yelp.}
%     \textsc{ClozeRec} selects different profile dimensions for two users with distinct preferences. For each user, we show four representative kept dimensions and three representative dropped dimensions out of 18 total; percentages denote the base rate at which each dimension is selected across all test users.}
%     \label{fig:yelp_case}
%     \vspace{-0.5em}
%     \label{fig:case_yelp}
% \end{figure}

\begin{table}[!t]
\centering

\begin{tabular}{llc}
\toprule
Symbol & Description & Value \\
\midrule
$B$        & Group size (masks per user) & $32$ \\
$\epsilon$ & PPO clip range & $0.2$ \\
$\beta_{\text{start}}$ & Initial entropy coefficient & $0.05$ \\
$\beta_{\text{end}}$   & Final entropy coefficient (annealed) & $0.005$ \\
$\lambda$  & Range penalty weight & $0.005$ \\
$c$        & Logit-clip bound ($\tanh$ squash) & $3.0$ \\
$\delta$   & Standardization stability constant & $10^{-6}$ \\
\bottomrule
\end{tabular}
\caption{GRPO training hyperparameters.}
\label{tab:hyper}
\end{table}

\begin{table*}[!t]
\centering
\resizebox{\textwidth}{!}{
\begin{tabular}{l cccccc cccccc cccccc}
\toprule
\multirow{2}{*}{\textbf{Strategy}}
& \multicolumn{6}{c}{\textbf{MovieLens}}
& \multicolumn{6}{c}{\textbf{Amazon Books}}
& \multicolumn{6}{c}{\textbf{Yelp}} \\
\cmidrule(lr){2-7}
\cmidrule(lr){8-13}
\cmidrule(lr){14-19}

& HR@3 & HR@5 & N@3 & N@5 & N@10 & \#Dim
& HR@3 & HR@5 & N@3 & N@5 & N@10 & \#Dim
& HR@3 & HR@5 & N@3 & N@5 & N@10 & \#Dim \\
\midrule

Empty mask
& 0.3007 & 0.5003 & 0.2126 & 0.2942 & 0.4535 & 0
& 0.3034 & 0.5046 & 0.2120 & 0.2942 & 0.4526 & 0
& 0.2919 & 0.4981 & 0.2865 & 0.2865 & 0.4465 & 0 \\

All mask
& 0.4710 & 0.6457 & 0.3625 & 0.4340 & 0.5477 & 15
& 0.5239 & 0.7028 & 0.4009 & 0.4744 & 0.5705 & 20
& 0.3863 & 0.5919 & 0.2919 & 0.3763 & 0.5065 & 18 \\

Random mask
& 0.4879 & 0.6646 & 0.3723 & 0.4449 & 0.5530 & $6^{*}$
& 0.5108 & 0.6981 & 0.3908 & 0.4674 & 0.5645 & $10^{*}$
& 0.4474 & 0.6455 & 0.3356 & 0.4171 & 0.5312 & $12^{*}$ \\

Global\_best mask
& 0.5082 & 0.6677 & 0.3754 & 0.4613 & 0.5679 & 8
& 0.4988 & 0.6862 & 0.3812 & 0.4616 & 0.5604 & 8
& 0.4057 & 0.6166 & 0.2953 & 0.3813 & 0.5074 & 4 \\

\midrule

\textbf{\textsc{ClozeRec}}
& \textbf{0.5293} & \textbf{0.7001} & \textbf{0.4177} & \textbf{0.4879} & \textbf{0.5843}
& $7^{*}$
& \textbf{0.5594} & \textbf{0.7371} & \textbf{0.4377} & \textbf{0.5107} & \textbf{0.5961}
& $9^{*}$
& \textbf{0.4488} & \textbf{0.6488} & \textbf{0.3378} & \textbf{0.4232} & \textbf{0.5348}
& $13^{*}$ \\

\bottomrule
\end{tabular}
}
\caption{
Ablation study on dimension selection strategies for cloze-based user profiling across three datasets. \#Dim denotes the number of selected profile dimensions.
For strategies with user-varying mask sizes, $^{*}$ marks the most frequently selected number of dimensions across users.
The best available result in each column is shown in \textbf{bold}.}
% \textit{Global\_best} selects the best-performing fixed mask on the
% \emph{training} set and evaluates it on the test set, while
% \textit{Random} samples masks randomly.
\label{tab:mask_ablation}
\end{table*}

\subsection{Does the Policy Generate Useful User Profiles?}
Table~\ref{profile_case} compares three profiles built from the same 50-book history.
LettinGO's 1{,}016-word generation restates the user's genre (science fiction and fantasy) sixteen times with a fact true of 86\% of the history and therefore useless for discriminating among candidates, while never once mentioning the moral, political, or justice-related vocabulary that characterizes the held-out target, a debut grimdark political fantasy.
\textsc{ClozeRec} instead spends its far smaller budget on the distinguishing texture: two dimensions, \texttt{tone\_intelligence} (``gritty, immersive, and morally complex with high stakes'') and \texttt{representation} (``diverse, complex, and morally ambiguous characters''), supply in fifteen words the only moral-complexity signal present in any profile.

The contrast is sharpest in what \textsc{ClozeRec} omits. Both free-form baselines correctly surface the user's series loyalty, a genuine and verifiable pattern spanning several multi-book franchises, and LettinGO encodes it as an explicit rule that predicts \emph{neutral} for unknown or debut authors.
Applied to this target --- a first book by a new author --- that rule points the wrong way. \textsc{ClozeRec} left \texttt{series\_loyalty} out of its selected subset entirely, not because the signal is unextractable, but because it is actively misleading here. Selection therefore does more than compress: it suppresses valid but counterproductive evidence that free-form generation, lacking any mechanism to withhold, faithfully reproduces.
\begin{table*}[t]
\centering
\footnotesize
\begin{minipage}{\textwidth}
\raggedright\scriptsize
\textbf{Color key:} \GEN{genre/domain} \textbullet\ \THM{theme/setting} \textbullet\
\CRA{craft/grounding} \textbullet\ \TON{tone/stakes} \textbullet\
\SEN{sentiment} \textbullet\ \SER{series} \textbullet\
\RED{redundant} \textbullet\ \WRONG{incorrect} \textbullet\
\ELID{} omitted low-information text; plain text denotes connective words.
\end{minipage}
\par\vspace{3pt}

\begin{tabularx}{\textwidth}{@{}>{\raggedright\arraybackslash}p{3.1cm}Y@{}}
\toprule
\textbf{Method (length)} & \textbf{Retained, color-labeled text} \\
\midrule

% \rowcolor{crowhead}
\textbf{LangPTune-RLSO} \newline \textit{trained free-form, 198 words, complete} &
\ELID{} Okay \ELID{} reviews: \newline
\textbf{Overall Preference:} the user enjoys \GEN{Science Fiction and Fantasy} books, particularly those with a \TON{strong action element} and \CRA{well-developed worlds}. They \WRONG{consistently rate books in the 4.0 range,} \WRONG{indicating a solid enjoyment but not necessarily a passionate,} \WRONG{``must-read'' level of enthusiasm} \GT{avg.\ rating 4.52; 56\% of books rated the maximum $\bigstar$5}.
\newline
\textbf{Military Sci-Fi/Space Opera:} a significant portion of ratings (\SER{the \textit{Dark Age} series} and \SER{\textit{Spoils of War}}) fall here; they appreciate stories involving \THM{military operations, space battles, and strategic conflict}. \SER{The Dark Age series, in particular, seems to be a consistent favorite due to its blend of established lore and new authors.}
\newline
\textbf{Fantasy with Unique Settings:} \textit{Dragon Coast} and \textit{The Gods Who Chose Us} demonstrate an interest in \GEN{fantasy worlds that deviate from traditional tropes}; they appreciate imaginative settings, unique magic systems, and intriguing concepts.
\newline
\textbf{Intrigue \& Political Thrillers:} \textit{By Temptations and By War} and \textit{BattleTech: Divided We Fall} highlight a liking for stories with \SER{political maneuvering, espionage, and shifting alliances}; the user seems to enjoy the \TON{complexity of power struggles and the consequences of decisions}.
\newline
\textbf{Character-Driven Stories (with Action):} \RED{while action is important, the user also values well-developed characters and interesting relationships.} \textit{In the Palace of Shadow and Joy} shows a preference for stories with \TON{strong character dynamics and a fast pace}.
\newline
\textbf{Series Engagement:} the user is clearly invested in series, evidenced by repeated mentions of \SER{Dark Age}, \SER{Battletech}, and \WRONG{Imperial Marines} \GT{only 1 Imperial Marines title appears in the history --- no repetition to observe} series. \RED{They are eager to see where these storylines go and appreciate the continuity and world-building within them.}
\newline
\textbf{Format \& Presentation:} \WRONG{the user appreciates signed copies of books,} \WRONG{as evidenced by notes about winning books in giveaways} \GT{reviews mention winning 3 Goodreads giveaways; none mention signed copies}. \RED{This suggests they value the author connection and the added value of a signed edition.}
\newline
\ELID{} In essence \ELID{} intricate plots.
\\

\midrule
\textbf{Lettingo (trained, free-form)} \newline \textit{1{,}016 words, untruncated --- shown at $\sim$28\% length} &
The user exhibits a strong, consistent preference for \GEN{science fiction and fantasy genres}, with a highly positive sentiment (\textit{like}) toward the majority of titles. Only a small number of titles (\textit{Revenger}, \textit{Imminent Domain: Finding Goldilocks}) received a dislike \ELID{} exceptions tied to specific tropes or execution rather than genre itself.
\newline
\GEN{Science Fiction} appears with \SEN{very high frequency (over 30 entries)}, dominant, including space operas, military sci-fi, scrapyard-ship narratives \ELID{} \GEN{Fantasy} appears with \WRONG{high frequency (15+ entries)} \GT{actual: 8 --- nearly 2$\times$ overstated}, including space fantasy, urban fantasy, mythic elements \ELID{} \RED{key subgenre interests: space opera \ELID{} military and war themes \ELID{} epic world-building \ELID{} action-driven plots.}
\newline
Thematically: frequent \THM{references to epic scale and cosmic settings} \ELID{} repeated exposure to \THM{militarized futures and conflict} \ELID{} positive reception of \TON{strong character arcs and personal agency} \ELID{} consistent appreciation for \CRA{world-building with depth} \ELID{} titles with a \TON{tone of action, suspense, and determination} are consistently liked. \RED{What the user dislikes: \textit{Imminent Domain} \ELID{} \textit{Revenger} \ELID{} inference: values dynamic plots, strong world-building, active protagonists.}
\newline
On series-driven consumption: the user has read multiple entries in series such as Star Carrier, The Edge, Warstrider, BattleTech, and \WRONG{The Revenger Series} \GT{only 1 entry --- the profile's own dislike example, two sections earlier} \SER{showing comfort with continuity}. Favoritism for \SER{established series} \ELID{} openness to \SER{new series.}
\newline
\ELID{} Red Flags for Dislike Prediction: watch for slow pacing \ELID{} consistent tone. \ELID{} Predictive Sentiment Rules: sci-fi/fantasy genre, space/war setting, action pacing, world-building, active protagonist $\to$ likely to like \ELID{} \WRONG{a known, well-regarded series (BattleTech, Star Carrier)} \WRONG{$\to$ high likelihood of like.} \WRONG{An unknown or new author with no prior track record} \WRONG{$\to$ neutral.} \GT{target is exactly this case: a debut by an unfamiliar author; ground truth is \emph{like}, not neutral}
\newline
\ELID{} Final Summary: Sci-Fi \& Fantasy Enthusiast \ELID{} narrative momentum. \ELID{} \WRONG{Prediction confidence: high (85--90\%)} \GT{unfalsifiable; no method given}. \ELID{} Recommendation for Target Book Evaluation: prioritize genre alignment \ELID{} proven quality.
\\

\midrule
\textbf{\textsc{ClozeRec}} \newline \textit{155 words(81 slot-filling words), complete, 13/20 dims} &
This user's preferred \GEN{genres are science fiction and fantasy with military action}. This user's preferred \THM{topics are space warfare, technological transcendence, and supernatural conflict}. This user's \SEN{rating strictness is strict, consistently high ratings}. This user's preference for evidence rigor is driven by \CRA{logical worldbuilding and scientific plausibility}. This user's preferred narrative structure is \TON{episodic with clear arcs and military or mission-based progression}. This user's preferred learning style is experiential and scenario-based with strong contextual immersion. This user's preferred pacing is \TON{fast, relentless, and action-driven with minimal downtime}. This user's preferred \TON{tone is gritty, immersive, and morally complex with high stakes}. This user's preferred narrative craft is \CRA{high-stakes action and immersive worldbuilding}. This user's preferred emotional payoff is intense, satisfying confrontation and resolution. This user's preferred \TON{stakes are survival, rebellion, and technological transcendence}. This user's preferred audience age levels are adult-oriented sci-fi and fantasy. This user's preferred character perspective is \TON{diverse, complex, and morally ambiguous characters}.
\\
\bottomrule
\end{tabularx}

\caption{\textbf{\textsc{ClozeRec}'s profile is concise yet target-relevant.} For the same Amazon Books user and held-out target \textit{The Justice of Kings}, our 155-word profile captures the key signals needed for prediction, including gritty tone, moral complexity, and high-stakes conflict, while the free-form profiles are substantially longer and contain redundant or inaccurate information. Although the shared dimension base includes established-\SER{series} preference, the policy does not select it because the target is the debut of a new series, making this signal irrelevant to the current prediction. Underlined red spans (\WRONG{example}) indicate claims that contradict the user's interaction history.}
\label{profile_case}
\end{table*}
% \end{document}